\documentclass[conference]{IEEEtran}
\IEEEoverridecommandlockouts
\usepackage{cite}
\usepackage{amsmath,amssymb,amsfonts}
\usepackage{algorithmic}
\usepackage{graphicx}
\usepackage{textcomp}
\usepackage{xcolor}
\usepackage{booktabs}

\def\BibTeX{{\rm B\kern-.05em{\sc i\kern-.025em b}\kern-.08em
    T\kern-.1667em\lower.7ex\hbox{E}\kern-.125emX}}
\begin{document}

\title{A Meta-Prompting Multi-Agent Framework with Self-Media Filtering for Authentic Smart Cultural Tourism Planning\\
\thanks{This research was funded by Science and Technology Projects of Xizang Autonomous Region, China, project title "Research and Application of LLM-based Intelligent Tourism Service System for Xizang", grant number XZ202401ZY0008.}
}

\author{\IEEEauthorblockN{1\textsuperscript{st} Shuai Yan*}
\IEEEauthorblockA{\textit{College of Computer and Software} \\
\textit{Chengdu Jincheng College}\\
Chengdu 611731, China \\
yanshuai1@cdjcc.edu.cn}
*Corresponding author
~\\
\and
\IEEEauthorblockN{2\textsuperscript{nd} Jinyu Xi}
\IEEEauthorblockA{\textit{College of Computer and Software} \\
\textit{Chengdu Jincheng College}\\
Chengdu 611731, China \\
xijinyu@cdjcc.edu.cn}
~\\
\and
\IEEEauthorblockN{3\textsuperscript{rd} Shuhao Zou}
\IEEEauthorblockA{\textit{College of Computer and Software} \\
\textit{Chengdu Jincheng College}\\
Chengdu 611731, China \\
zoushuhao@cdjcc.edu.cn}
~\\
\and
\IEEEauthorblockN{4\textsuperscript{th} Ying Wang}
\IEEEauthorblockA{\textit{College of Computer and Software} \\
\textit{Chengdu Jincheng College}\\
Chengdu 611731, China \\
wangying9384@cdjcc.edu.cn}

\and
\IEEEauthorblockN{5\textsuperscript{th} Yang Xu}
\IEEEauthorblockA{\textit{College of Computer and Software} \\
\textit{Chengdu Jincheng College}\\
Chengdu 611731, China \\
xuyang88@cdjcc.edu.cn}

\and
\IEEEauthorblockN{6\textsuperscript{th} Ke Wang}
\IEEEauthorblockA{\textit{College of Computer and Software} \\
\textit{Chengdu Jincheng College}\\
Chengdu 611731, China \\
wangke@cdjcc.edu.cn}
}

\maketitle

\begin{abstract}
Smart cultural tourism demands authentic, dynamic decision support—yet LLMs hallucinate and raw UGC is noisy. To bridge this, we propose a meta-prompting multi-agent framework that filters self-media noise via a lightweight DQC pipeline (32 KB, 0.6 s/post) and coordinates domain-specific knowledge via parallel prompt generation. The end-to-end workflow completes planning in $\approx 1.83$ minutes, enabling real-time deployment on edge devices. Evaluated on Tibet travel planning, our method outperforms baselines in authenticity (+49.25\% ablation gain), cost-effectiveness, and usability, with automated 9-dim evaluation confirming robustness. The framework enables reliable, experience-grounded LLM reasoning in vertical domains.
\end{abstract}


\section{Introduction}
\label{sec:introduction}
With the continuous advancement of smart cultural tourism initiatives, the application of big data and artificial intelligence (AI) technologies in tourism services is deepening progressively~\cite{b1}. Nevertheless, existing travel decision-support systems still predominantly rely on static databases, knowledge graphs, or conventional search engines, and thus struggle to fulfill users’ demands for authenticity, dynamism, and experience consistency in complex travel scenarios. In practice, users must synthesize multi-source information—including attraction experiences, transportation and dining options, budget alignment, and cultural context—when formulating travel plans, yet current systems offer only limited decision-support capabilities.

Although retrieval-augmented generation (RAG) leverages external knowledge, it remains vulnerable to noise in uncurated user-generated content (UGC) and lacks mechanisms to align heterogeneous inputs with domain-specific decision constraints—especially in high-stakes experiential domains like cultural tourism. Smart cultural tourism exhibits three domain-specific challenges that distinguish it from generic LLM applications:

{(a) High-stakes authenticity:} Factual errors—e.g., misattributing a pilgrimage route or fabricating a “secret monastery visit”—not only mislead users but risk cultural misrepresentation and irreversible trust erosion, unlike e-commerce, where recommendation diversity may compensate for inaccuracies, authenticity here functions as a de facto veto criterion.

{(b) Constraint entanglement:} A viable Tibet travel plan must holistically satisfy interdependent constraints—temporal (e.g., daylight hours), physiological (e.g., altitude acclimatization), financial (multi-tier budgeting), and socioreligious (e.g., dress codes, photography bans)—demanding structured agent coordination rather than monolithic generation.

{(c) Noise asymmetry:} Marketing-oriented UGC is prevalent in travel platforms—as evidenced by multimodal marketing analysis showing over half of high-visibility travel posts contain implicit or explicit promotional intent~\cite{b2}. Its persuasive language (e.g., “hidden gem only locals know”) deliberately mimics authentic experience cues, thereby fooling standard RAG systems into propagating deceptive yet fluent hallucinations.

Yet self-media UGC—though rich in experiential detail—suffers from high noise, structural fragmentation, and susceptibility to hallucination when fed directly into LLMs. To bridge this gap, this study makes three concrete contributions:

(i) We design a travel-tailored Data Quality Control (DQC) pipeline that filters marketing bias and low-fidelity content under small-sample conditions, enabling reliable UGC integration for domain grounding.

(ii) We propose a meta-prompting multi-agent workflow that decouples domain-knowledge access from plan synthesis, mitigating error propagation and enabling parallel optimization across itinerary, dining, and narrative dimensions.

(iii) We construct a reusable 9-dimension automated evaluation framework, empirically weighted to real-world priorities (e.g., authenticity, cost-effectiveness), providing objective benchmarking for domain-specific LLM decision systems.

Built upon these contributions, we implement and validate a self-media–enhanced framework for Tibet travel planning. Experimental results confirm that DQC-filtered UGC boosts authenticity by 49.25\% (ablation), and the meta-prompting agent architecture outperforms sequential and skeleton-based alternatives in stability and multi-dimensional quality—demonstrating a practical pathway toward trustworthy, experience-grounded intelligent tourism services~\cite{b3}.

\section{Methodology}
\label{sec:2}
\begin{figure*}[t]
\centering
\includegraphics[width=\textwidth]{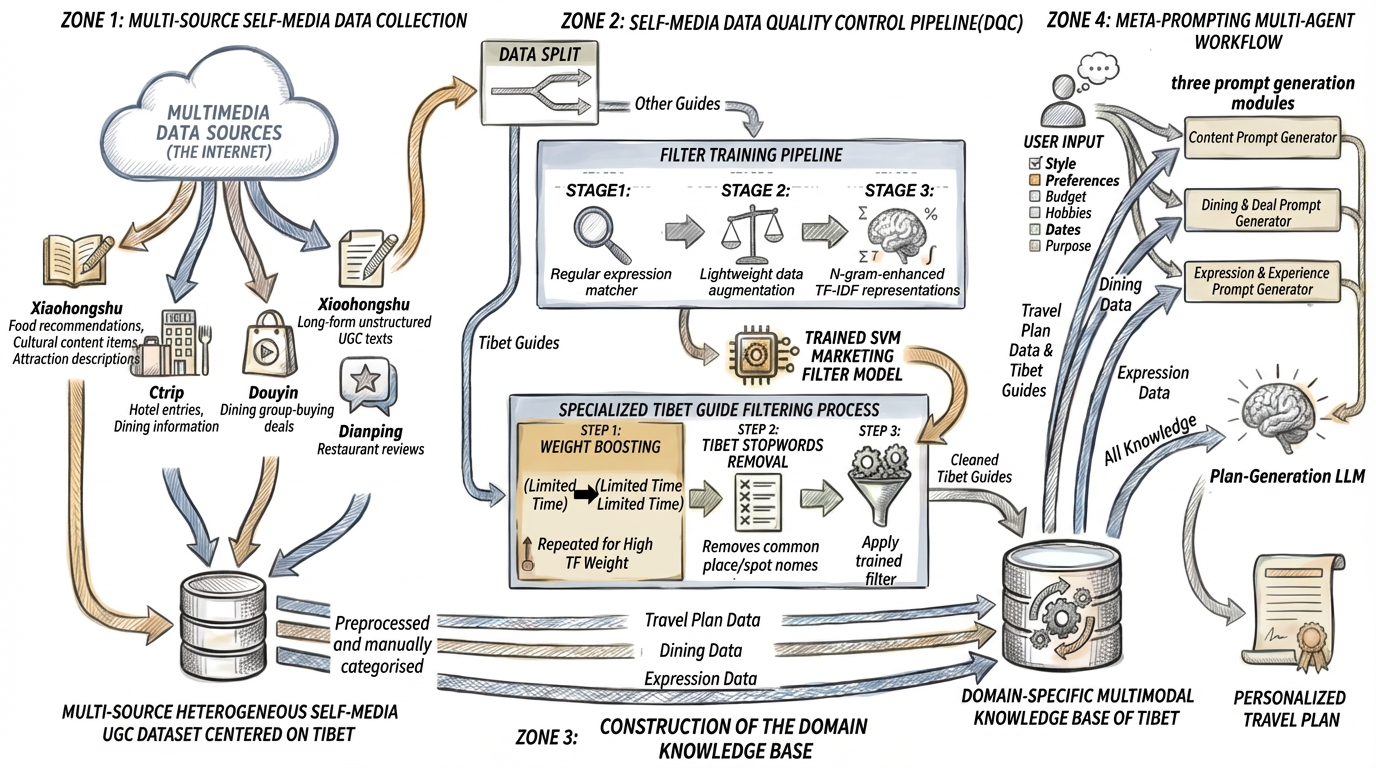}
\caption{End-to-end workflow of the proposed framework.}
\label{fig:fig1}
\end{figure*}

We propose a self-media–enhanced, meta-prompting multi-agent framework to address three challenges in smart cultural tourism: high UGC noise~\cite{b4}, poor structuralization of heterogeneous data~\cite{b5}, and unreliable decisions prone to hallucination~\cite{b6}.
As Fig.~\ref{fig:fig1} shows, the end-to-end pipeline comprises: ZONE 1 (multi-source UGC collection), ZONE 2 (self-media data quality control pipeline), ZONE 3 (construction of the domain knowledge base), and ZONE 4 (meta-prompting multi-agent workflow).

\subsection{Self-Media Data Quality Control Pipeline (DQC)}
\label{subsec:2.1}
A travel-planning–tailored DQC pipeline filters marketing bias and low-fidelity UGC via a binary Noise Filtering Module (NFM), trained exclusively on non-Tibet travel posts: positive (authentic, non-promotional travel narratives from other destinations) versus negative (promotional or thematically weakly relevant posts), annotated via marketing-feature matching.

{(a) Marketing Feature Identification \& Pre-Screening:} Drawing on domain expertise, we define a marketing vocabulary comprising 8 expression patterns (e.g., scarcity framing, exclusivity claims)~\cite{b7}. Rule-based regex matching enables lightweight pre-annotation, reducing class imbalance and enhancing NFM discriminability without costly manual labeling.

{(b) Data \& Feature Enhancement:} 
To counter data scarcity, we apply simple data augmentation (SDA)—specifically, synonym replacement and random deletion~\cite{b4}—alongside N-gram–enhanced TF-IDF. Two domain-specific enhancements are introduced: (i) marketing-term weight boosting, to amplify discriminative cues, and (ii) Tibet-specific stopword removal, to prevent frequent location names (e.g., “Lhasa”, “Potala”) from being misinterpreted as quality signals. This ensures robust DQC performance even under small-sample conditions~\cite{b2}.

\subsection{Meta-Prompting Multi-Agent Workflow}
\label{subsec:2.2}
We propose a meta-prompting multi-agent workflow that decouples LLMs from direct execution to structured prompt generation~\cite{b8}.It comprises three stages:

{(a) User requirement parsing:} Extracts structured constraints (dates, budget, preferences) as a shared basis for downstream agents, ensuring coherence.

{(b) Domain-aware prompt construction:} Three agents operate in parallel, interfacing with DQC filtered knowledge bases to generate specialized prompts: (i) Content Prompt Generator: Uses Tibet guides \& travel plan data $\rightarrow$ ensures itinerary feasibility \& authenticity ($S_{\mathrm{CA}}$), (ii) Dining \& Deal Prompt Generator: Leverages restaurant reviews and group-buying data to optimize cost-effectiveness ($S_{\mathrm{FVM}}$) and food energy reasonableness ($S_{\mathrm{FER}}$), 
(iii) Expression \& Experience Prompt Generator: Mines stylistic and emotional patterns from experiential UGC to enrich text quality ($S_{\mathrm{TQ}}$: fluency, coherence, cultural appropriateness).

{(c) Prompt fusion \& global planning:} The three prompts are concatenated with semantic tags (e.g., [Content Prompt Generator], [Dining \& Deal Prompt Generator], [Expression \& Experience Prompt Generator]) and fed to the Plan-Generation LLM via a meta-instruction: “Synthesize a coherent travel plan respecting all constraints and domain signals” yielding a final output with high authenticity, coherence, and practicality.

By replacing sequential execution with parallel prompt assembly, the framework mitigates error propagation and enables concurrent multi-dimensional optimization.

\subsection{Multi-Dimensional Evaluation Framework for Generated Content in Smart Cultural Tourism Scenarios}
\label{subsec:2.3} 
To systematically evaluate the quality and usability of generated travel plans, this study proposes an automated evaluation framework encompassing nine core dimensions. Aligned with the practical demands of smart cultural tourism scenarios, the framework prioritizes food energy reasonableness, text quality, and food value-for-money~\cite{b5}. During evaluation, we utilize the APIs of Qwen3-Max and Qwen-Max to design dedicated prompt templates and granular scoring rubrics for each dimension, and average the results over multiple evaluation rounds to mitigate the stochasticity of single-generation outputs~\cite{b9}. The raw composite score ($S_{\mathrm{raw}}$) is defined as:
\begin{equation}
\begin{split}
S_{\mathrm{raw}} = 0.1 \times \bigl( 
& 0.05 S_{\mathrm{IC}} + 0.05 S_{\mathrm{SR}} + 0.05 S_{\mathrm{PA}} +\\
&  0.1 S_{\mathrm{CA}}  + 0.15 S_{\mathrm{FD}} + 0.2 S_{\mathrm{FER}} + \\
& 0.2 S_{\mathrm{TQ}} + 0.2 S_{\mathrm{FVM}} 
\bigr)
\end{split}
\label{eq:eq1}
\end{equation}

where $S_{IC}$, $S_{SR}$, $S_{PA}$, $S_{CA}$, $S_{FD}$, $S_{FER}$, $S_{TQ}$, $S_{FVM}$ denote Itinerary Completeness, Schedule Reasonableness, Personalization Alignment, Content Authenticity, Food Diversity, Food Energy Reasonableness, Text Quality, and Food Value-for-Money, respectively. Crucially, weights are empirically calibrated—not uniformly assigned—to reflect user priorities observed in pilot interviews: authenticity and cost-effectiveness receive highest emphasis (0.1 and 0.2), aligning with the domain’s high-stakes, budget-sensitive nature.

\section{Experiments} 
\label{sec:3}
\subsection{Small-Sample, Multi-Source Heterogeneous Self-Media UGC Dataset}
\label{subsec:3.1}

We construct a Tibet-centered UGC dataset from Xiao-hongshu, Ctrip, Douyin, and Dianping to support travel planning and validate DQC stability under low-resource conditions~\cite{b10}. Following a unified pipeline (collection–preprocessing–annotation–KB construction), data are categorized into travel, dining, and expression types~\cite{b11}\cite{b12}.
Crucially, the DQC classifier is trained exclusively on 1,341 curated Xiaohongshu posts from non-Tibet destinations: after rule-based marketing annotation (Section II-A), these samples—comprising 882 authentic travel narratives (positive) and 459 promotional/weakly relevant posts (negative)—are split 8:2 into training and test sets, with zero Tibet-related data involved at any stage.The trained DQC model is then applied to filter authentic Tibet UGC, and only the DQC-accepted Tibet content—along with other Tibet-specific structured data (e.g., guides, reviews, deals)—forms the domain knowledge base underpinning the meta-prompting multi-agent workflow~\cite{b13}.
The distribution and functions of the data source platforms are as follows:

{(a) Xiaohongshu:} 600 non-Tibet travel plans used for training the DQC classifier, 140 Tibet travel plans awaiting DQC filtering, and 70 items each in the categories of food, culture, and attractions—covering fine-grained scenarios (e.g., pilgrimage, seasonal routes)—to enhance output authenticity and contextual richness.

{(b) Ctrip:} 100 hotel + 50 restaurant entries (highly structured), enabling precise geospatial and service-attribute grounding. 

{(c) Douyin \& Dianping:} 1,000 reviews + 70 group-buying deals, supplementing user demand and market dynamics to support food recommendations and value-for-money assessment.

After data augmentation, the final classifier training set comprises 882 positive samples (authentic, non-Tibet-related travel narratives) and 459 negative samples (promotional or weakly relevant posts, labeled via rule-based marketing feature matching), yielding a positive-to-negative ratio of $\approx 1.92{:}1$—a deliberate bias toward preserving authentic content, given the prohibitively high cost of false negatives (i.e., misclassifying genuine travel narratives as promotional) in cultural authenticity–sensitive tasks.

\subsection{Classifier Selection for the DQC}
\label{subsec:3.2}
To identify the optimal noise classifier for DQC, this study compares Logistic Regression (LR) and Linear Support Vector Machine (Linear SVM) under a unified feature representation---namely, TF-IDF with N-grams (1,2)~\cite{b14}~\cite{b15}. During training, Simple Data Augmentation (SDA)---including synonym replacement and random deletion---is applied to mitigate overfitting and poor generalization caused by data scarcity~\cite{b4}. Models trained with SDA are labeled with the suffix \texttt{\_aug} (e.g., \texttt{SVM\_aug}).

\begin{figure}[t]
\centering
\includegraphics[width=\linewidth]{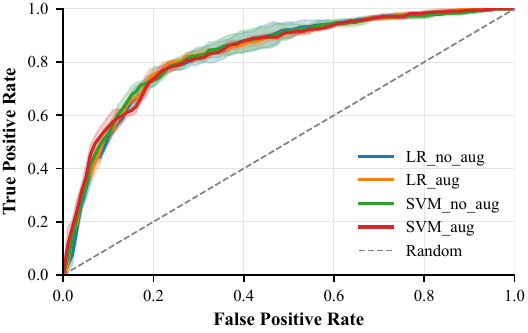}
\caption{Receiver Operating Characteristic (ROC) Curve for Independent Test Set.}
\label{fig:fig2}
\end{figure}

\begin{figure}[t]
\centering
\includegraphics[width=\linewidth]{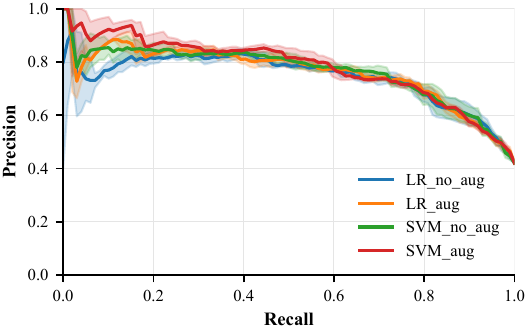}
\caption{Precision-Recall (PR) Curve for Independent Test Set.}
\label{fig:fig3}
\end{figure}

Fig.~\ref{fig:fig2} and Fig.~\ref{fig:fig3} show the classification performance on the independent test set, while Table~\ref{tab:tab1} reports the mean AUC (Area Under the ROC Curve) and mean AUPRC (Area Under the Precision-Recall Curve) across multiple runs. The results show that \texttt{SVM\_aug} achieves the highest mean AUC (0.84, 95\% CI: [0.80, 0.88]), outperforming all other variants. Furthermore, its mean AUPRC improves by 2.63\% over the non-augmented SVM (\texttt{SVM\_no\_aug}), demonstrating that SDA enhances robustness in imbalanced text classification. In terms of mean AUPRC, \texttt{SVM\_aug} also slightly outperforms \texttt{LR\_aug} (0.78 vs. 0.77).
Given the primary focus on AUC for noise filtering and the proven robustness of Linear SVM in handling high-dimensional sparse features, this study selects \texttt{SVM\_aug} as the core classifier for DQC~\cite{b13}.

\begin{table}[t]
\centering
\caption{Evaluation Results of Two Classifier Training Strategies on Augmented vs. Non-Augmented Data.}
\label{tab:tab1}
\begin{tabular}{lcc}
\toprule
\hline
\textbf{Train Methods} & \textbf{Mean AUC [95\% CI]} &\textbf{Mean AUPRC [95\% CI]} \\
\hline
\midrule
LR\_no\_aug   & 0.83 [0.79, 0.88] & 0.74 [0.67, 0.83]\\
LR\_aug     & 0.84 [0.79, 0.88]& 0.77 [0.68, 0.84] \\
SVM\_no\_aug & 0.83 [0.80, 0.89] & 0.76 [0.69, 0.85] \\
\textbf{SVM\_aug}     & \textbf{0.84} [0.80, 0.88] & \textbf{0.78} [0.70, 0.85] \\
\hline
\bottomrule
\end{tabular}
\end{table}

\subsection{Model Selection and Multi-Agent Workflow Design}
\label{subsec:3.3}
To jointly evaluate generation quality and output stability, we introduce a stability penalty score, denoted as Score, defined as~\cite{b16}:
\begin{equation}
\text{Score} = S_{\mathrm{raw}} - \lambda \times \mathrm{Std}(S_{\mathrm{raw}}), \quad \lambda = 0.5
\label{eq:eq2}
\end{equation}
where $S_{\mathrm{raw}}$ is the raw composite score, and $\mathrm{Std}(S_{\mathrm{raw}})$ is its standard deviation over multiple generation runs.

As shown in Table~\ref{tab:tab2}, we select DeepSeek-V3.1 as the base LLM, as it attains the highest {Mean($S_{\mathrm{raw}}$)}(0.812) and lowest {Std($S_{\mathrm{raw}}$)}(0.030), indicating superior quality–stability balance~\cite{b17}.

\begin{table}[t]
\centering
\caption{Performance Scores of Different Base Models Under the Baseline Workflow.}
\label{tab:tab2}
\begin{tabular}{lccc} 
\toprule
\hline
\textbf{Model} & \textbf{Mean($S_{\mathrm{raw}}$)} & \textbf{Std($S_{\mathrm{raw}}$)} & \textbf{Score} \\
\hline
\midrule
DeepSeek\_R1      & 0.797 & 0.050 & 0.772 \\
DeepSeek\_V3      & 0.747 & 0.079 & 0.708 \\
\textbf{DeepSeek\_V3.1} & \textbf{0.812} & \textbf{0.030} & \textbf{0.797} \\ 
DeepSeek\_V3\_0324 & 0.799 & 0.053 & 0.773 \\
\hline
\bottomrule
\end{tabular}
\end{table}

Using this unified model, we compare three multi-agent workflows for integrating Tibet-specific DQC-filtered UGC:

{(a) Sequential Chain (SC):} Prone to error propagation. 

{(b) Skeleton-Refinement (SR):} Improves coherence but sacrifices flexibility. 

{(c) Meta-Prompting (MP):} Parallel domain-specific prompt generation + centralized fusion, minimizes inter-module coupling.

As shown in Table~\ref{tab:tab3}, MP achieves the highest composite score (0.7497) and leads in {$S_{\mathrm{FER}}$}, {$S_{\mathrm{TQ}}$}, and {$S_{\mathrm{FVM}}$}, while exhibiting the lowest {$\mathrm{Std}(S_{\mathrm{raw}})$}—confirming its advantage in consistency and domain adaptability~\cite{b8}. Its advantage stems from decoupled, parallel prompt construction enhancing consistency, domain adaptability, and stability~\cite{b8}. MP is thus adopted as the final workflow.

\begin{table}[t]
\centering
\caption{Performance Scores of the Three Frameworks Across Key Evaluation Dimensions.}
\label{tab:tab3}
\begin{tabular}{lccc} 
\toprule
\hline
\textbf{Metric} & \textbf{SC} & \textbf{SR} & \textbf{MP} \\
\hline
\midrule
\textbf{$S_{\mathrm{FER}}$}     & 0.8325 & 0.8250 & \textbf{0.8525} \\
\textbf{$S_{\mathrm{TQ}}$}     & 0.8475 & 0.8525 & \textbf{0.8650} \\
\textbf{$S_{\mathrm{FVM}}$}    & 0.2676 & 0.2723 & \textbf{0.2771} \\
\textbf{$S_{\mathrm{raw}}$}    & 0.7453 & 0.7523 & \textbf{0.7577} \\
\textbf{$\mathrm{Std}(S_{\mathrm{raw}})$} & 0.0168 & 0.0247 & \textbf{0.0159} \\
\textbf{Score}        & 0.7369 & 0.7400 & \textbf{0.7497} \\
\hline
\bottomrule
\end{tabular}
\end{table}

\subsection{Ablation Study Based on Meta-Prompting}
To assess the specific contributions of the self-media knowledge base to travel plan generation, we conducted three ablation experiments based on the optimal workflow architecture---MP---using the full-knowledge configuration (Full) as the baseline. In each ablation, a domain-specific self-media knowledge base is removed and replaced with web search results, and the resulting performance changes are measured. The ablation settings are defined as follows:\\
\label{subsec:3.4}
{(a) RMC (Remove Content KB):} The content knowledge base---comprising DQC-filtered Tibet travel guides and attraction descriptions---is removed and replaced with web search results. This setting assesses the dependency of core itinerary planning on the content knowledge base.

{(b) RMDN (Remove Dining KB):} The dining knowledge base---including restaurant reviews and dining group-buying deals---is removed and substituted with web search results. This evaluates the sensitivity of dining-related metrics---particularly Food Value-for-Money ($S_{\mathrm{FVM}}$)---to the removal of the dining knowledge base.

{(c) RME (Remove Expression KB):} The expression knowledge base---comprising experiential narratives, travelogues, and cultural UGC---is removed, reverting to generic web text sources. This assesses the impact on Text Quality ($S_{\mathrm{TQ}}$) and narrative expressiveness.

In all ablation settings, the MP workflow structure and the base LLM (DeepSeek-V3.1) were maintained. Thus, any observed performance changes can be attributed solely to the substitution of the knowledge source.

\section{Ablation Results and Analysis} 
\label{sec:4}
To assess the practical contributions of individual knowledge bases to system performance, we conducted ablation experiments based on the optimal workflow---Meta-Prompting (MP)---and used the Relative Improvement Percentage (RIP) to quantify performance changes upon component removal, as defined in \eqref{eq:eq3}:
\begin{equation}
\mathrm{RIP}(M, E) = \frac{\mathrm{Score}(M, E) - \mathrm{Score}(\mathrm{Full}, E)}{\mathrm{Score}(\mathrm{Full}, E)} \times 100\%
\label{eq:eq3}
\end{equation}
where $M$ denotes the ablation configuration (RMC, RMDN, or RME), and $E$ represents an evaluation metric. Fig.~\ref{fig:fig4} reports RIP values for each ablation setting, key observations are:

\begin{figure}[t]
\centering
\includegraphics[width=\linewidth]{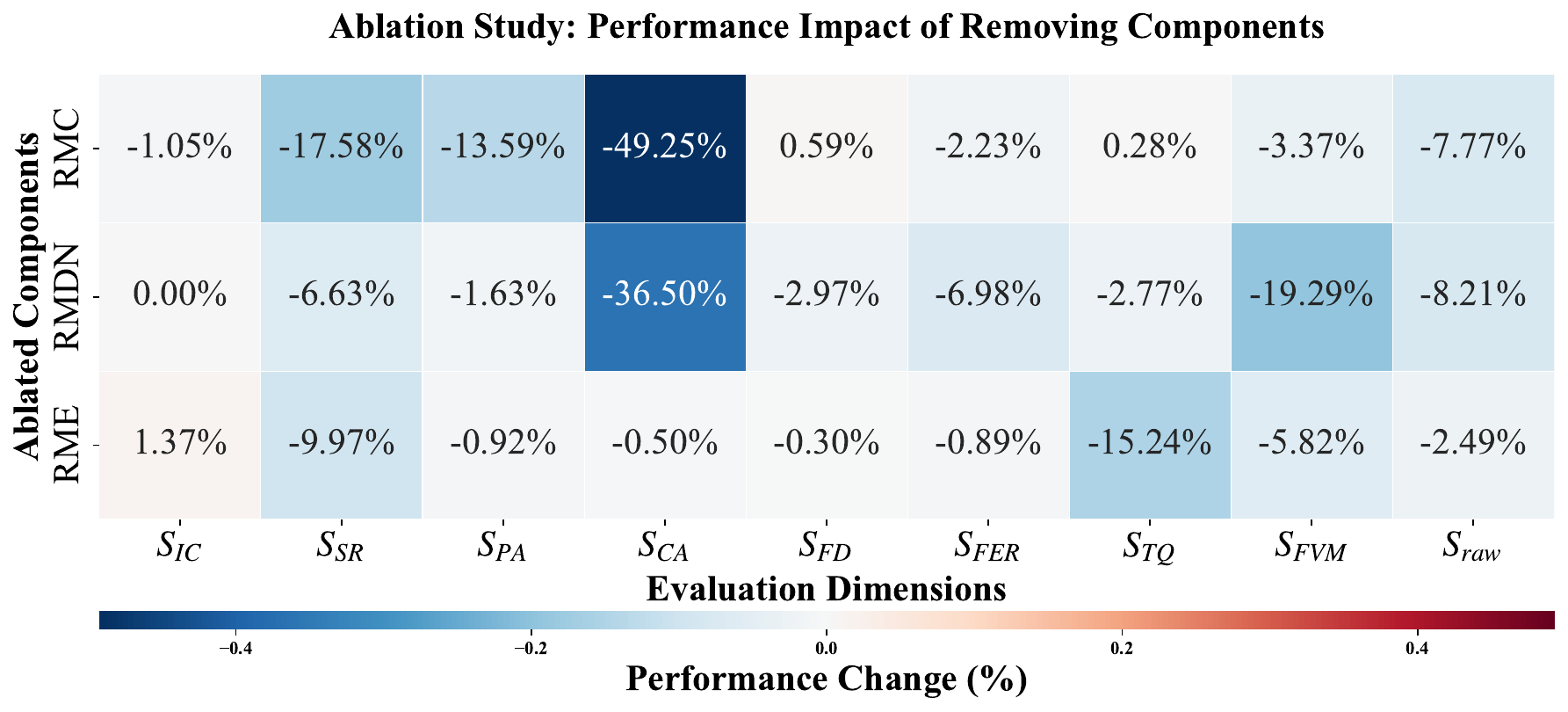}
\caption{RIP Results After Ablating Individual Modules.}
\label{fig:fig4}
\end{figure}

{(a) RMC ($-49.25\%$ in $S_{\mathrm{CA}}$):} Massive authenticity drop confirms DQC-filtered content is indispensable for grounding plans in real-world Tibet contexts—web results often hallucinate inaccessible sites or misattribute cultural practices.

{(b) RMDN ($-19.29\%$ in $S_{\mathrm{FVM}}$, $-6.98\%$ in $S_{\mathrm{FER}}$):} Dining knowledge strongly influences cost-effectiveness and food energy reasonableness, as real-time group-buy/review data enable precise value assessment.

{(c) RME ($-15.24\%$ in $S_{\mathrm{TQ}}$, $-9.97\%$ in $S_{\mathrm{SR}}$  ):} Without expression UGC, outputs become templated and emotionally flat, undermining user trust and schedule realism.

\section{Conclusion} 
\label{sec:5}
This study proposes a domain-specific intelligent decision-making framework for smart cultural tourism, integrating self-media data quality control with a meta-prompting-driven multi-agent collaborative workflow, validated through a real-world case study on Tibet travel planning. To address the high noise levels and pervasive marketing bias in self-media content, we developed a Data Quality Control (DQC) pipeline—comprising a Noise Filtering Module (NFM) and domain-specific enhancement strategies—based on non-Tibet, marketing-annotated UGC, TF-IDF, N-gram(1, 2) features, and Linear SVM, enabling effective filtering of low signal-to-noise ratio UGC from Tibetan destinations to yield a high-fidelity knowledge source for downstream decision support, experimental results demonstrated that DQC-processed UGC substantially improved model performance in content authenticity ($S_{\mathrm{CA}}$) and practical feasibility, with ablation studies confirming its critical role in mitigating hallucinations in culturally sensitive contexts---a +49.25\% gain in authenticity ($S_{\mathrm{CA}}$) directly quantified in Fig.~\ref{fig:fig4}. To further counter knowledge gaps and structural instability of generic LLMs in specialized domains, we designed a meta-prompting multi-agent framework that leverages DQC-filtered self-media knowledge: by decoupling the system into two functional layers—domain-specific prompt generation and global plan synthesis—it achieves structured integration of heterogeneous self-media knowledge while minimizing error propagation inherent in sequential dependencies, empirical evaluation confirmed that this architecture consistently outperforms baseline approaches (e.g., Sequential Chain and Skeleton-Refinement) in content quality, textual consistency, and system robustness. Notably, the DQC pipeline operates at 0.6 s/post on commodity CPU with only 32 KB memory footprint (16 KB for model loading $+$ 16 KB per-post inference), and the full meta-prompting workflow completes planning in $\approx 1.83$ minutes, enabling real-time deployment on edge devices (e.g., Raspberry Pi) or low-cost cloud services—offering unprecedented accessibility for resource-constrained tourism SMEs in remote regions. Finally, recognizing the multidimensional and hard-to-quantify nature of travel decision tasks, we constructed an automated evaluation framework comprising nine core metrics in \eqref{eq:eq1}, enabling comprehensive, objective assessment of LLM outputs across key dimensions—including authenticity ($S_{\mathrm{CA}}$), logical coherence, cost-effectiveness ($S_{\mathrm{FVM}}$), and text quality ($S_{\mathrm{TQ}}$), beyond validation in the Tibet-specific context, this framework offers a reusable and extensible methodology for benchmarking domain-adapted LLMs in smart cultural tourism and other vertical sectors.

\section{Summary and Future Work} 
\label{sec:6}
Although this study validates the efficacy of self-media filtering and meta-prompting for authentic Tibet travel planning, three deeper research trajectories emerge—not as mere engineering extensions, but as pathways toward culturally grounded AI.

{(a) Perceptual Authenticity Via Multimodal Grounding:} Current reliance on textual UGC limits verification of on-site reality—for instance, whether a “remote monastery” remains accessible after natural events, or whether a “local dish” adheres to traditional preparation. To address this, future work plans to integrate vision-language alignment using multimodal LLMs (e.g., Qwen-VL), leveraging geo-tagged Douyin videos to cross-validate itinerary feasibility through visual scene analysis (e.g., road conditions, crowd levels), detect presentation drift in dining (e.g., Tibetan butter tea served in disposable cups versus traditional wooden bowls) and anchor cultural narratives in material evidence (e.g., architectural features, ritual artifacts). This shift—from linguistic plausibility to perceptual fidelity—is essential for high-stakes heritage applications.

{(b) Adaptive Knowledge Evolution:} The current DQC pipeline assumes static marketing patterns, yet influencer strategies evolve rapidly (e.g., “anti-marketing” framing: “Not sponsored—but you should try”). We aim to develop a self-evolving DQC module that monitors temporal shifts in UGC via online clustering of emerging expression patterns, employs LLM-as-a-critic to flag novel hallucination vectors (e.g., AI-synthesized travelogues), and triggers human-in-the-loop re-annotation only for high-impact anomalies, thereby enabling sustainable domain adaptation with minimal labeling overhead.

{(c) Equitable Cultural Representation:} Automated planning may reinforce dominant narratives (e.g., Lhasa-centric itineraries) while marginalizing minority communities (e.g., Qiang or Monpa villages). To mitigate this, we propose participatory knowledge curation: collaborating with local cultural custodians to co-design DQC filtering criteria (e.g., distinguishing “respectful” from “exploitative” UGC), introducing fairness-aware weighting in the evaluation framework (e.g., bonus scoring for inclusion of intangible heritage sites), and releasing community-validated knowledge base snapshots as open benchmarks—transforming the system from a tourism optimizer into a tool for digital cultural preservation.

\end{document}